\documentclass[sigconf, nonacm]{acmart}

\usepackage{pvldb}% VLDB/PVLDB formatting overrides, see pvldb.sty for details.
\renewcommand\vldbdoi{XX.XX/XXX.XX}
\renewcommand\vldbpages{XXX-XXX}
\renewcommand\vldbavailabilityurl{https://github.com/ZhaoFuheng/SWAN-AISQL}

\usepackage{booktabs}
\usepackage{listings}
\definecolor{SQLBackground}{HTML}{F2F6F8}
\definecolor{SQLBorder}{HTML}{CCD7DF}
\lstdefinestyle{sqlblock}{
  language=SQL,
  backgroundcolor=\color{SQLBackground},
  frame=single,
  rulecolor=\color{SQLBorder},
  framerule=0.3pt,
  framesep=3pt,
  xleftmargin=4pt,
  xrightmargin=4pt,
  showstringspaces=false
}

\newcommand{\swan}{SWAN-AISQL}
\newcommand{\swanbench}{\texorpdfstring{SWANBench~2.0}{SWANBench 2.0}}
\newcommand{\aisql}{AISQL}

\begin{document}
\title{SWAN-AISQL: Relational Techniques for Efficient Semantic Query Execution}

% \author{Fuheng Zhao}
% \affiliation{%
%   \institution{\todo{affiliation}}
%   \city{}
%   \country{}
% }

\author{Fuheng Zhao}
\affiliation[obeypunctuation=true]{\institution{University of Utah}\city{}\country{}}
\email{fuheng.zhao@utah.edu}

\author{Paweł Liskowski}
\affiliation[obeypunctuation=true]{\institution{Snowflake}\city{}\country{}}
\email{pawel.liskowski@snowflake.com}

\author{Ganesh Gopalakrishnan}
\affiliation[obeypunctuation=true]{\institution{University of Utah}\city{}\country{}}
\email{ganesh@cs.utah.edu}

\author{Chunwei Liu}
\affiliation[obeypunctuation=true]{\institution{Purdue University}\city{}\country{}}
\email{chunwei@purdue.edu}

\author{Dimitris Tsirogiannis}
\affiliation[obeypunctuation=true]{\institution{Snowflake}\city{}\country{}}
\email{d.tsirogiannis@snowflake.com}

\begin{abstract}

Semantic AISQL queries are increasingly used to analyze mltimodal data at scale by combining relational operators with semantic operators, in which semantic operators send requests to
large language model (LLM) endpoints. As a result, in semantic queries, model inference dominate the execution
cost, especially when a plan repeats requests or evaluates inputs that later operators
discard. 
We present \swan{}, a query engine built as a DuckDB extension. 
At planning time, the optimizer uses semijoin reduction, limit pushdown, and semantic filter pull-up to restrict inference to rows that survive relational operations. At execution time, AIMaps evaluate each semantic operator once per distinct input and share its answer across rows. For semantic joins, a factorized representation lets the engine use these shared answers to prune candidate matches before materializing joined tuples and also limiting intermediate growth after semantic filter pull-up. The engine orders predicates at runtime based on evaluation cost, learned selectivity, and the number of rows that can reuse each answer. For the requests that remain, it schedules those with common prompt prefixes to take advantage of provider-side caching.
\textcolor{black}{\textcolor{black}{In an evaluation of six AISQL systems across five workloads from three benchmarks,} \swan{} ranks among the top two for
answer quality on four workloads.}
\textcolor{black}{\swan{} achieves the lowest average query latency on three of the five workloads.
On the remaining two, MOVIE and ECOMM, it achieves the highest answer quality and ranks second in average query latency.}
On \swanbench{}, speedups in average query latency range from \textcolor{black}{$1.3\times$ over BlendSQL to $6.2\times$ over PLOP-DP}.
On HybridBench, \swan{} uses PLOP-DP's semantic prompt templates and
matches its answer quality with 17.5\% fewer requests,
\textcolor{black}{22.2\%} lower inference cost, and
\textcolor{black}{17.8\%} lower average query latency.
\par
\end{abstract}

\maketitle

\vldbtopmatter

\section{Introduction}
\label{sec:intro}

{\color{black}
Foundation models have become increasingly capable of interpreting and reasoning about domain-specific content in unstructured text, images, and multimodal documents~\cite{brown2020language,kojima2022large,liu2023visual}.
These advances have sparked interest in both academia and industry in using foundation models to extend declarative querying to multimodal data~\cite{madden2024databases,lotus,palimpzest,cortexaisql,kleczek2026avalanchebench, swan}. Such queries often combine information inferred from text or images with structured attributes. The \aisql{} paradigm supports this combination by integrating large language model (LLM) inference into declarative query languages such as SQL through semantic operators~\cite{swan,blendsql,cortexaisql}. 
Users can express multimodal analyses as \aisql{} queries that combine semantic operators with relational filters, joins, and aggregates. In \aisql{}, a semantic operator sends a prompt, constructed using each input tuple, to an LLM for inference. A single request can take orders of magnitude
longer than evaluating a relational predicate on the same tuple (e.g., hundreds of milliseconds versus nanosecond latency). Across
many tuples, inference charges can dominate the total latency and monetary cost of the query~\cite{larch,LiskowskiCompositionalOL}.

As a result, many studies have focused on reducing the \aisql{} query cost with the trade-offs among answer quality,
latency, and inference cost. For example, model cascades and routing techniques use a cheaper and weaker model for some
requests to reduce the overall inference cost and the semantic query latency; However, the weaker model is generally less capable, and hence, the speedup is at the cost of reducing the query accuracy~\cite{zeighami2025cut,zhang2026aroute,zhang2026octoselector,kang2020approximate}. A similar approach is to train a lightweight proxy model online and then uses it to answer a subset of requests~\cite{googleproxy}. Like model cascades and routing, this approach can speed up query execution at the expense of
query accuracy. 
Another interesting direction is prompt batching, which can reduce query
latency by processing multiple inputs in a single model call~\cite{nousdb, trummer2025implementing, qi2026sema}.
However, the model's answer for a given input can be influenced by the other inputs in the same prompt, and accuracy can decline as batch size increases~\cite{cheng2023batchpromptingefficientinference}.

In our work, we aim to reduce the cost and latency of \aisql{} queries while
preserving answer quality. 
In high-stakes applications such as medical analysis, users may need to screen clinical notes for treatment complications more quickly while retaining every case flagged by the unoptimized query using their preferred LLM.
To account for variability in LLM outputs when comparing query plans, we assume that, for a given model configuration and response contract, identical prompts receive the same response within a query. 
We note that this behavior can be enforced through query-level response caching technique~\cite{hellerstein1996query}, and query-level response caching is an established technique in AISQL systems such as Cortex
AISQL~\cite{LiskowskiCompositionalOL} and BlendSQL~\cite{blendsql}. The cache reuses the first
recorded response when the full prompt, model configuration, and response
contract match. Under this assumption, optimized execution returns a result that
unoptimized execution of the same \aisql{} query could produce.

\textcolor{black}{The main challenge in reducing the execution cost and latency of \aisql{} queries while preserving answer quality is deciding which LLM calls are necessary and when to issue them.
Some optimizations that save work in relational queries can make semantic queries more expensive by triggering unnecessary LLM calls. For example, when a query references a common table expression (CTE) several times, a relational optimizer may materialize it once to avoid recomputing it at each reference. If the CTE contains a semantic projection, materialization can trigger inference on rows that every reference later discards.
Vectorized execution can also repeat work when many join matches share the same input to a scalar semantic operator. The query-level cache lets those matches reuse one LLM response, but the engine may still look up the same prompt for each occurrence, both within and across chunks. Pushing a semantic filter below a join can trigger inference on rows that have no join partner.
Semantic operators also create opportunities to reduce inference cost and latency. With an unordered \texttt{LIMIT}, the engine can issue requests incrementally and stop issuing new ones once enough rows qualify. Sending an entire chunk at once can waste calls when only a few more qualifying rows are needed.
The best order for evaluating semantic filters can also vary across rows~\cite{larch}. A single order for the entire table can miss opportunities for reuse. When several rows share an input to one predicate in a conjunction, testing it first can rule out all those rows with one rejection and avoid separate calls to evaluate the next predicate. Other rows may benefit from a different order.
Finally, when several requests share a prompt prefix, the engine can schedule a cache write before issuing the requests that reuse it, provided the expected savings outweigh the cost of the write.}

In this work, we present \swan{}, an \aisql{} engine built on DuckDB~\cite{raasveldt2019duckdb} that adapts relational optimization techniques to reduce the cost and latency of semantic queries while preserving answer quality. We treat LLM inference as the primary cost in both query planning and execution. Plan rewrites reduce the set of inputs that require inference, while runtime optimizations determine which requests to issue next and which tuples can share each response. We make the following contributions:

\begin{enumerate}
  \item \textbf{Query planning.} 
  \textcolor{black}{To avoid inference on inputs that cannot contribute to the result, we combine relational filter pushdown with semijoin reduction~\cite{yannakakis1981algorithms,bernstein1981power}.}
  In \swan{}, we selectively inline CTEs when doing so lets us push relational filters from individual references below semantic operators, reducing the number of rows sent to the LLM. Furthermore, when a query has no ordering requirement or its ordering depends only on stored columns (e.g., not \texttt{ORDER BY} a semantic operator), we push the limit below the semantic projection so that only the selected rows require inference for that projection.
  \textcolor{black}{PLOP-DP weighs inference and relational costs when choosing where to place a semantic filter~\cite{plop}. In \swan{}, we adopt an always-pull-up policy that places each semantic filter above the highest row-reducing relational operator it can safely cross (Section~\ref{sec:opt-pullup}). Pull-up can bring predicates from different join inputs together for runtime ordering. A cache-only prefilter at the original position discards inputs already known to fail. For supported joins, the planner chooses a factorized representation~\cite{factorized,antova2007world,olteanu2012factorised} so that pulling up a filter need not expand every candidate tuple.}
  
  % \item \textbf{Runtime execution.} For each semantic function expression, an AI
  %       region uses an AIMap to group rows by input across vectorized chunks.
  %       Each group shares one answer. For supported joins, factor graphs use
  %       answers for members and pairs to prune candidates before constructing tuples.
  %       We extend learned predicate ordering~\cite{larch} by considering how many
  %       rows can reuse each answer alongside request cost and predicted selectivity.
  %       A pushed unordered limit stops new requests once enough rows qualify.

  % \item \textbf{Runtime execution.} Within an AI region, \swan{} maintains an AIMap for each semantic function expression. The AIMap groups rows with identical semantic inputs across vectorized chunks so that one model response serves every row in the group. We extend learned predicate ordering~\cite{larch} to account for this reuse: when choosing the next request, \swan{} considers its cost, predicted selectivity, and the number of rows that can share its answer. For supported joins, \swan{} uses factor graphs to prune candidate matches based on semantic answers for individual join inputs and input pairs before constructing joined tuples. For a pushed-down unordered limit, the engine stops issuing new requests as soon as enough rows qualify.
  
  \item \textbf{Runtime execution.} In \swan{}, semantic operators integrate with DuckDB's vectorized relational operators through an execution operator called an \emph{AI region}. As input chunks arrive, an AIMap for each semantic function expression groups rows with identical inputs across chunks. The region evaluates each distinct input once and appends the result to every row with the same semantic input.
  \textcolor{black}{We extend Larch's learned per-row predicate ordering~\cite{larch} to account for this sharing. When choosing the next predicate, \swan{} spreads the cost of a new call over the average number of rows that share its input and updates selectivity estimates as answers arrive. Moreover, when a join uses a factor graph, the graph applies each answer directly to the shared input or pair. A rejection prunes every candidate that depends on it and can leave other inputs without a join partner, all before the engine enumerates surviving tuples.}
  For a pushed-down limit, the engine stops issuing new requests as soon as enough rows qualify.

  \item \textbf{Inference cost.} \swan{} uses the query's execution state to estimate how often the remaining LLM requests will reuse a prompt prefix. If the expected savings from discounted reads exceed the cache-write premium, the scheduler writes the prefix to the provider's cache. Requests that share the prefix can then read it at the lower input-token rate, while independent requests proceed without waiting for the write.
\end{enumerate}

We compare \swan{} with five other semantic query systems on five workloads from
\swanbench{}~\cite{swan}, SemBench~\cite{sembench}, and HybridBench~\cite{plop}.
\swan{} ranks in the top two for answer quality on four workloads and achieves
the lowest average query latency on three.
On the remaining two (MOVIE and ECOMM), it ranks first in answer quality
and second in latency.
In \swanbench{}, \swan{} achieves speedups ranging from $1.3\times$ over BlendSQL to $6.2\times$ over PLOP-DP.
HybridBench provides a controlled comparison with PLOP-DP because both systems use the same prompt templates and receive identical responses for matching requests. Under these conditions, \swan{} matches PLOP-DP's answer quality with 17.5\% fewer model calls, \textcolor{black}{22.2\%} lower inference cost, and \textcolor{black}{17.8\%} lower average query latency.
% Our ablation studies show that factorized execution reduces local execution time and peak memory at a fixed request count, multiplicity-aware predicate ordering reduces model calls when inputs repeat, and provider prefix caching lowers input-token charges.

The remainder of this paper is organized as follows.
In Section~\ref{sec:interface}, we introduce the query model and architecture of
\swan{}. Section~\ref{sec:opt} describes its planning, runtime, and inference cost optimizations. Section~\ref{sec:eval} presents the benchmark results and ablation studies.
We discuss related work in Section~\ref{sec:background} and conclude with a discussion in
Section~\ref{sec:conclusion}.
\par}

\section{\swan{} System Overview}
\label{sec:interface}

\swan{} focuses on efficient execution of AISQL queries. These queries
combine relational operators, such as filters, joins, and aggregations, with semantic operators
whose prompts, model configuration, and response contracts specify their inference computation.
The system is built on top of DuckDB. All the semantic operator were implemented as normal 
operators and integrated with DuckDB's planner. Because an LLM invocation is orders of magnitude
slower than per-tuple relational processing~\cite{larch}, \swan{} \textcolor{black}{uses a combination of planning and runtime
optimizations} to avoid unnecessary inference, control relational work, and reduce the latency and
monetary cost of the remaining requests. \textcolor{black}{We begin with a running example, then describe the query model and system architecture.} Section~\ref{sec:opt} details the optimizations.

% Queue the wide architecture figure on the opening page, near its discussion.
\begin{figure*}[t]
  \centering
  % Editable source: system_overview.pptx. The PNG is its high-resolution slide export.
  \includegraphics[width=\textwidth]{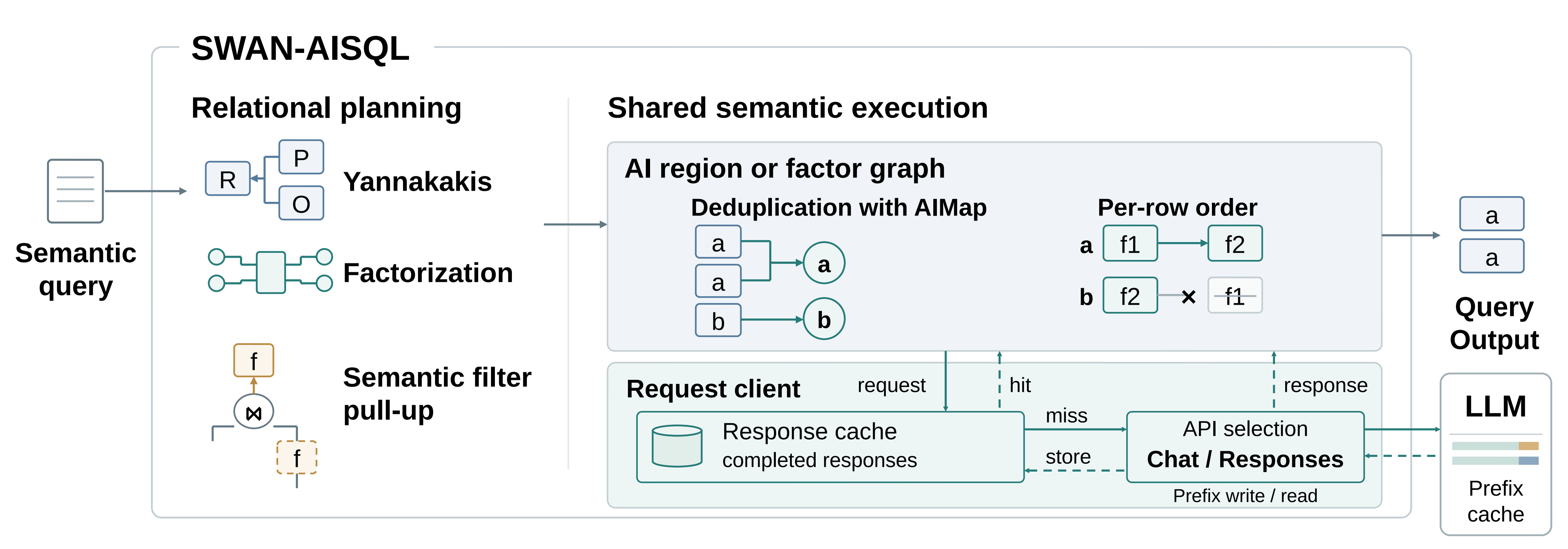}
  \caption{\swan{} architecture. AI regions and factor graphs deduplicate inputs and schedule
    predicates internally. Cache hits return responses directly. New requests use the selected API.
    \textcolor{black}{Dashed $f$ marks the cache-only prefilter below the join.}}
  \Description{A semantic query enters \swan{}. Relational planning applies supported
    Yannakakis reductions, plans factorization, and lifts semantic filters across relational operators that preserve their inputs and query semantics. A dashed f on
    the join's right input marks a cache-only filter check. An operator boundary encloses AI-region or
    supported factor-graph execution, including input sharing and predicate scheduling. AIMap
    deduplicates inputs in the operator's shared state.
    Two occurrences of input a converge on one shared input entry, while b has its own entry.
    For the illustrated conjunction, a evaluates f1 then f2 and passes both. Input b evaluates f2
    first and fails, skipping f1. Both a occurrences remain in Query Output. An arrow from the
    AI-region or factor-graph boundary leads to these output rows. Dictionary sharing is
    specific to each semantic function and compatible request configuration. A separate inference
    loop connects execution to a shared request client. Separate boxes show the response cache and
    Chat or Responses API. A selected request first checks the response cache. A hit returns its
    completed response directly to semantic execution. A miss without an equivalent pending request
    proceeds through the API to an external LLM provider, which maintains the prefix cache. The API
    returns the response to semantic execution and stores successful responses in the response cache.
    Concurrent consumers can share a pending request.
    Prefix reuse saves input processing while each distinct request still receives its own answer.}
  \label{fig:system-overview}
\end{figure*}

\subsection[Running Example]{\textcolor{black}{Running Example}}
\label{sec:interface-example}
\textcolor{black}{Listing~\ref{lst:challenge-sql} shows a \swanbench{} query that returns the names and dates of the five latest Formula~1 races held before 2000 for which results are available. The benchmark masks the race dates, so the query uses \texttt{ai\_complete} to infer each date from the race name and year.}

% Source: SWAN_bench/queries/aisql/formula_1-24.sql.
% Redundant column qualifiers are omitted; the inference prompt is unchanged.
\noindent\begin{minipage}{\columnwidth}
\begin{lstlisting}[style=sqlblock,basicstyle={\ttfamily\small\color{black}},captionpos=t,caption={\swanbench{} query.},label={lst:challenge-sql}]
SELECT name, ai_complete(
  'On what date was this Formula 1 race held? race: '
  || year || ' ' || name ||
  ' Answer with the date only, in YYYY-MM-DD format.'
) AS date
FROM races WHERE year < 2000
  AND raceId IN (SELECT raceId FROM results)
ORDER BY year DESC, round DESC LIMIT 5;
\end{lstlisting}
\end{minipage}

\noindent\begin{minipage}{\columnwidth}
\begin{lstlisting}[style=sqlblock,language=Python,backgroundcolor=\color{black!3},rulecolor=\color{black!20},captionpos=t,caption={DataFrame implementation (pseudocode).},label={lst:challenge-dataframe}]
q = races[races["year"] < 2000]
q = q[q["raceId"].isin(results["raceId"])].copy()
q["date"] = q.apply(infer_date, axis=1)
answer = (q.sort_values(
    ["year", "round"], ascending=False)
  .head(5)[["name", "date"]])
\end{lstlisting}
\end{minipage}

\textcolor{black}{In the DataFrame program in Listing~\ref{lst:challenge-dataframe}, \texttt{apply} infers a date for every qualifying race before \texttt{head(5)} selects the five to return. In the SQL query, the stored year and round determine that selection. \swan{} can therefore select the five races first and infer their dates with at most five distinct LLM requests. Moving \texttt{apply} after \texttt{head(5)} gives the DataFrame program the same evaluation order.}

\subsection{Query Model}
\label{sec:interface-functions}

Queries compose standard SQL operators with the semantic functions in
Table~\ref{tab:semantic-functions}. These functions expose model inference as typed SQL expressions:
a filter returns a Boolean value, a classification returns a label, and a score returns a number.
They can appear in selections, projections, or join conditions. For example, a semantic join can test
whether a review describes a problem that a seller's offer addresses: the prompt combines review text
from one input with an offer description from the other. A condition that classifies only the review
reads columns from just that input, even when it appears in a join condition.
Users specify the computation in SQL, while \swan{} chooses where and how to evaluate its semantic
expressions.

\begin{table}[htbp]
  \centering
  \caption{Semantic functions and their output types.}
  \label{tab:semantic-functions}
  \small
  \begin{tabular}{@{}llp{0.40\columnwidth}@{}}
    \toprule
    Function & Result & Purpose \\
    \midrule
    \texttt{ai\_filter} & \texttt{BOOLEAN} & Test a natural-language condition \\
    \texttt{ai\_classify} & \texttt{VARCHAR} & Choose a supplied label \\
    \texttt{ai\_score} & Numeric & Score an input against a rubric \\
    \texttt{ai\_complete} & \texttt{VARCHAR} & Generate text or schema-constrained output \\
    \texttt{ai\_agg} & \texttt{VARCHAR} & Summarize a list of values \\
    \texttt{ai\_embed} & \texttt{FLOAT[]} & Obtain an embedding \\
    \texttt{ai\_image} & \texttt{VARCHAR} & Mark an image reference in a prompt \\
    \bottomrule
  \end{tabular}
\end{table}

A semantic request is identified by its input, instruction, model configuration, and response contract.
Two occurrences of the same review can therefore share a classification under the same label set,
whereas a filter and a classification over that review remain different requests.
We specify a JSON response schema for each semantic function. Requests use the provider's
structured-output API.
Filtering, classification, scoring, and aggregation extract a typed \texttt{result} field;
\texttt{ai\_complete} supports a caller-supplied schema.
\textcolor{black}{The default \texttt{ai\_filter} schema also asks for an
explanation in a \texttt{reasoning} field. Asking the model to explain its decision
can improve answer accuracy and adds output tokens to each filter response.
Section~\ref{sec:eval} reports end-to-end answer quality and inference cost
with this schema on \swanbench{} and SemBench.}
SQL aggregation forms the lists consumed by \texttt{ai\_agg}.

Our optimizations assume fixed request answers within a query, as described with response caching in
Section~\ref{sec:interface-oracle}. Predicates use SQL's three-valued logic, and answer sharing preserves
all tuple occurrences in the result bag. A constructed \texttt{NULL} input produces \texttt{NULL} without a model
request. A failed request or unparseable row response also produces \texttt{NULL}. Supported
concatenated prompts retain available fields when other fields are missing; an input whose referenced
fields are all \texttt{NULL} remains \texttt{NULL}.

\subsection{System Architecture}
\label{sec:interface-execution}
% \chunwei{I actually assume to read this first at the beginning of this section. But this is probably minor.}
Figure~\ref{fig:system-overview} shows how \swan{} connects relational planning, shared semantic
execution, and a common LLM client. The planner combines relational rewrites with semantic filter
placement to reduce the inputs that require inference \textcolor{black}{(Section~\ref{sec:opt-pullup})}.
\textcolor{black}{For supported semantic joins, the planner can choose a \emph{factor graph}
that represents join-side members and their candidate pairs. It evaluates shared conditions
before expanding surviving tuples (Section~\ref{sec:opt-join}).}
Relational operators use vectorized
execution over columnar chunks, typically holding up to 2,048 rows in our implementation.
\textcolor{black}{The sink of an \emph{AI region} receives these chunks from
upstream relational operators and buffers their rows.} An \emph{AIMap} for each \textcolor{black}{semantic function expression} associates
distinct input keys with the row occurrences that depend on their answers. The maps persist across
chunks, so repeated inputs in later chunks reuse existing requests and answers.
\textcolor{black}{When a Boolean expression combines several \texttt{ai\_filter} predicates
with \texttt{AND} or \texttt{OR}, the AI region chooses which predicate to evaluate next
for each row. Once the expression's result is known for a row, it skips the remaining
predicates for that row (Section~\ref{sec:opt-region}).}

\phantomsection\label{sec:interface-oracle}
\textcolor{black}{When a semantic expression requires inference, the AI region sends the
request to the shared LLM client.}
The client reuses cached responses and coalesces identical requests already in flight, keyed by the
full prompt, model configuration, and response contract. \textcolor{black}{The response cache is
scoped by \aisql{} query text by default.} Independent requests execute under a
shared concurrency limit across semantic operators, allowing inference to overlap with further
input processing. The client also manages provider-side prefix reuse
\textcolor{black}{(Section~\ref{sec:opt-prefix})} and API selection.
\textcolor{black}{As answers arrive, the AI region updates the rows that depend
on them and schedules any further inference they require. Its source returns resolved
rows to downstream operators, preserving their multiplicities.}

\section{Query Optimization}
\label{sec:opt}
\label{sec:opt-principles}
\label{sec:opt-pipeline}

Semantic operators make LLM inference a major bottleneck in \aisql{} execution, changing the
trade-offs behind query planning and execution. This creates opportunities to revisit established
design choices across the system. \swan{} addresses these opportunities through three groups
of optimizations: relational optimizations reduce inference inputs and control join intermediates;
semantic operator optimizations share answers and adapt predicate evaluation; and
\textcolor{black}{provider prefix caching reduces the cost of repeated prompt content.}

\subsection{Semantic Filter Placement and Ordering}
\label{sec:opt-existing}

PLOP~\cite{plop} and Larch-Sel~\cite{larch} study complementary semantic filter optimizations
in separate works. PLOP studies placement in the relational plan, using relational restrictions
to avoid requests for inputs that cannot contribute to the result. Larch-Sel studies per-input
predicate ordering: a small model running on the CPU predicts pass probabilities, which guide
LLM evaluations toward likely short-circuit opportunities to reduce expected inference work.

\subsubsection{Semantic Filter Pull-Up}
\label{sec:opt-pullup}
Semantic filter pull-up delays a predicate until after relational operators that may eliminate
its inputs. For an inner join, a filter $f$ depending only on relation $R$ can move from
$\sigma_f(R)\bowtie S$ to $\sigma_f(R\bowtie S)$, \textcolor{black}{provided the swap preserves SQL results and $f$ builds the same
prompt from each surviving $R$ row before and after the join.} With response caching and request deduplication, repeated occurrences of
the same request share one answer. Fresh LLM calls therefore depend on distinct uncached request
keys rather than the number of joined rows. Consider $R=\{r_1,r_2,r_3\}$.
With an empty response cache, complete evaluation of $f$ before the join requires three fresh
calls. If $S$ has one join partner each for $r_1$ and $r_2$ but none for $r_3$, the join removes
$r_3$. Evaluating $f$ afterward reduces fresh calls from three to two.
Alternatively, if $S$ has three join partners for $r_1$, two for $r_2$, and one for $r_3$, the join
produces six candidate rows. Evaluating $f$ afterward still requires only three fresh calls:
all occurrences of each $R$ tuple share one answer. Thus, eliminating request keys can reduce inference,
while multiplying their occurrences leaves fresh calls unchanged. Pull-up does not increase fresh
calls in either case, although the amount of relational work can change.

% It finds that keeping a selective filter below a join can reduce execution time on complex
% multiway joins. 

{\color{black}
\textcolor{black}{Theorem~4.1 in PLOP~\cite{plop} shows that, with function caching,
pulling a semantic filter above non-blocking operators cannot increase the number of LLM
calls needed to evaluate that filter. Pull-up can still increase the cost of a join by delaying
a filter that would have removed rows from its input. PLOP compares always pulling filters
up with choosing their placement by dynamic programming to balance the semantic and relational works.
Its dynamic program minimizes $C_{\mathrm{LLM}}+\alpha C_{\mathrm{rel}}$,
where $C_{\mathrm{rel}}$ includes repeated cache probes.} In \swan{}, AIMaps group identical inputs to reduce repeated request processing and cache probes. An AI region still processes each tuple produced by the join. For supported joins, \swan{} uses a factor graph to keep shared inputs and pairs compact and enumerates only the surviving joined tuples (Section~\ref{sec:opt-join}).
\textcolor{black}{To avoid extra LLM calls, \swan{} stops pull-up
when the next operator would invoke the LLM on rows the filter would reject.} For example, evaluating the birth-year semantic filter before the height semantic projection ensures that the engine infers heights only for qualifying players.
\textcolor{black}{When} \swan{} pulls a filter above a join, it can leave a cache-only
prefilter at the scan to reduce the work done by the join. A scan chunk may
contain many rows with the same input to a predicate. The prefilter looks up
that input once. If the cached answer is false, it removes all those rows
before the join. \textcolor{black}{On Q17, a multiway join in PLOP's HybridBench, \swan{} averages \textcolor{black}{145.3} LLM calls and \textcolor{black}{14.0}\,s across three replays,
compared with 2,178 calls and \textcolor{black}{133.0}\,s for PLOP-DP, as shown in
Section~\ref{sec:eval-agentbench}.}
% In the fan-out example, a cached rejection for $f(r_1)$ removes $r_1$ before the
% join, so the engine never constructs the three tuples that would contain it.
% All other rows pass through to the join, and the lifted filter issues any
% model calls still needed.
\par}

\subsubsection{Learned Per-Row Semantic Filter Ordering}
\label{sec:opt-prior-order}
For a conjunction $f_1(x)\land f_2(x)$, evaluating a predicate likely to return false first creates
an opportunity to skip the other call. For a disjunction, an early true answer provides the
corresponding opportunity. Which predicate is more promising can differ across inputs.
{\color{black}
Larch-Sel~\cite{larch} uses a lightweight multilayer perceptron running on the CPU to predict
$p_i(x)$, the probability that predicate $f_i$ passes for input $x$, from predicate and input
embeddings. Let $c_i(x)$ be the estimated cost of evaluating $f_i$ on this input. For the
conjunction above, evaluating $f_1$ first has expected cost $c_1(x)+p_1(x)c_2(x)$: the second
call is needed only when the first passes. The reverse order costs $c_2(x)+p_2(x)c_1(x)$.
A dynamic program extends this comparison to AND/OR expression trees, assuming independent
predicate outcomes. After each LLM answer, the expression is simplified and another predicate
is selected if needed. Observed answers also provide labels for online model updates, which
can overlap subsequent LLM calls. Predictions guide evaluation order; actual LLM answers
determine when the Boolean expression is resolved and remaining predicates can be skipped.
\par}

Request sharing couples these per-row decisions. \textcolor{black}{\swan{} extends
Larch's ordering with multiplicity-aware costs and query-local calibration
(Section~\ref{sec:opt-region}).} In the fan-out example, suppose $f_1$ and $f_2$
depend only on $R$. If $f_1(r_1)$ returns false, all three joined occurrences of $r_1$ fail the
conjunction and the unresolved request for $f_2(r_1)$ can be skipped.

The two techniques work well together. Semantic filter pull-up \textcolor{black}{can bring predicates from}
different join inputs into a common evaluation region, exposing more ordering choices and
short-circuit opportunities across those predicates. Learned pass probabilities can then guide
decisions across a larger part of the semantic plan, with online updates informing subsequent
choices. \swan{} combines semantic filter pull-up with \textcolor{black}{multiplicity-aware semantic predicate ordering} that
accounts for answers already available or requests in flight for other candidates.

\subsection{Rethinking Relational Optimization}
\label{sec:opt-pruning}

LLM inference changes which relational optimizations are worth performing. An extra scan or
semijoin can be worthwhile if it eliminates expensive model requests. Materializing a CTE that
includes LLM inference may cause model calls on inputs that later filters or joins discard. \swan{} therefore treats LLM inference as a first-class execution cost when revisiting
join reduction, CTE materialization, and join representation.

These choices affect both the distinct uncached requests that must be evaluated and the
relational work surrounding them. Join reduction spends relational work to remove unsupported
semantic inputs. CTE inlining exposes filters at each reference even when it repeats part of a
relational plan. \textcolor{black}{Factorized execution evaluates semantic predicates on shared
inputs or pairs and propagates rejections through the join graph before enumerating
the surviving tuples.} Together, these optimizations adapt relational execution to the cost
and sharing structure of LLM inference.

% For example, predicate
% transfer~\cite{predicate_transfer} reduces pre-filtering overhead by propagating compact Bloom
% filters in place of exact semijoins, allowing some false positives to pass to the later join. With semantic predicates, the trade-off also includes inference:
% removing an unsupported input before its semantic evaluation can avoid an expensive LLM call.

\subsubsection{Semijoin Reduction}
\label{sec:opt-semijoin}
Yannakakis reduction~\cite{yannakakis1981algorithms} removes tuples without join support through
\textcolor{black}{additional semijoin reductions}. The extra scans, hash-table accesses, and memory use can actually increase the overall
latency. Due to the overhead, it has limited direct adoption of
the algorithm in its original form~\cite{predicate_transfer, wang2025yannakakis+}. 
\textcolor{black}{In sematic query processing, the bottleneck shifts. After relational filter pushdown, \swan{} inserts exact semijoins that propagate
surviving join keys across join inputs before semantic evaluation. Let $R$ and $S$ denote the
inputs after applicable relational filtering. For join key $K$, let $R^*=R\ltimes\pi_K(S)$. Then}
\begin{equation}
  R^*\bowtie S=R\bowtie S.
  \label{eq:opt-semijoin}
\end{equation}
Placing reduction below a semantic filter on $R$ excludes inputs that the join later
discard, without waiting for their semantic answers. The semijoin preserves the multiplicity of
retained tuples. It saves fresh calls when it eliminates distinct uncached request keys.

% Removing some occurrences of a key that remains in the input does not by itself save a fresh
% call for that key.

% {\color{black}
% For example, in $R\bowtie S\bowtie T$, a relational filter on $T$ restricts the keys used to reduce
% $S$, whose surviving keys can then reduce $R$ before its semantic filter runs. Pushed-down filters
% feed the semijoin pipelines; the filtered inputs need not all be materialized before reduction
% begins. This extends the benefit of a cheap relational filter to avoid inference elsewhere in the plan.
% \par}

\subsubsection{CTE Inlining}
\label{sec:opt-cte}
CTE materialization is a standard relational optimization that avoids recomputing a subquery
at each reference. However, if it contains semantic
predicates, this can cause LLM calls before the filters and joins at its
references take effect. Inlining substitutes the CTE definition at each reference, allowing
those surrounding operations to restrict inputs before semantic evaluation. This can save model
requests while repeating relational computation.

By default, \swan{} \textcolor{black}{requests inlining when a CTE contains AI functions and can safely be copied at each reference} before relational
optimization. Each copy can benefit from predicate pushdown, join reduction, and factorized
planning. Inlining may repeat scans and joins. \textcolor{black}{We note that} CTEs containing volatile functions, such as
\texttt{random()}, are excluded.

{\color{black}
Users can disable AI-CTE inlining to keep a single materialized result shared by all references.
\swan{} can still reduce inference by removing CTE rows that none of those references need.
Suppose two references inner-join on the same CTE key and need key sets $A$ and $B$.
\swan{} places a semijoin before the CTE's semantic filter to retain only rows with keys in
$A\cup B$, then evaluates and materializes the reduced CTE once for both references.
Because removing a row affects every reference, this reduction requires collecting the needed
keys from all references on the same CTE key. If any reference lacks such a join-key restriction,
\swan{} skips the reduction.
\par}

\subsubsection{Factorized Semantic Joins}
\label{sec:opt-join}
{\color{black}
\textcolor{black}{Consider the semantic inner join $R\bowtie_f S=\sigma_f(R\times S)$. If row $r$ occurs $m$ times in $R$ and row $s$ occurs $n$ times in $S$, the Cartesian product contains $mn$ copies of $(r,s)$. All copies share one answer to $f(r,s)$. By keeping the input multiplicities, a factorized join can discard a rejected pair without enumerating its copies and count an accepted pair $mn$ times in the result. Now suppose $S$ also joins a third relation $T$ on a semantic predicate $g(s,t)$. A triple $(r,s,t)$ must satisfy both $f(r,s)$ and $g(s,t)$. When semantic filter pull-up (Section~\ref{sec:opt-pullup}) places $f(r,s)$ above the relational join with $T$, the join may emit many triples before $f$ rejects their shared pair $(r,s)$. A factorized join can discard the pair before enumerating any of those triples.}

\textcolor{black}{\swan{} considers a factor graph for cross products and inner
equijoins when each test in the semantic filter depends on a single input row or a pair of
rows. A test can be \texttt{ai\_filter} directly, or compare an \texttt{ai\_score} result
with a threshold, or check whether \texttt{ai\_classify} returns a particular label, or combined with boolean operations. 
In the three-way join above,
the graph evaluates $f(r,s)$ and $g(s,t)$ on their respective pairs. Evaluating $h(r,s,t)$
requires a joined triple. For an inner equijoin, the planner can use a factor graph when
the filters collectively reference both inputs, even if each key has only one match. If
all filters reference one input, the planner uses a relational join operator and can filter
that input before the join. Outer joins also use relational join operators.}

\textcolor{black}{During execution, \swan{} builds a factorized
representation~\cite{factorized} by storing each distinct input row once, together with its
multiplicity. We call each such row a \emph{member}. A unary predicate tests one member, and a
binary predicate tests a pair of members on an edge between two inputs. On an equijoin edge,
only members with matching keys can form a pair. Every candidate containing a given member
or pair shares its predicate result.
If a lifted filter rejects a member $r$, the graph
discards every match involving $r$ before enumerating those tuples. Rejections can also
propagate through a join chain. In the opening example, if $s$ has no remaining partner in $R$
that could satisfy $f(r,s)$, the graph removes $s$ and its pairs with $T$. It repeats this
step whenever a member loses its last possible partner on a required edge. Pairs whose
predicate is unresolved remain possible matches. For a disjunction, the engine prunes each
conjunctive term separately and counts a surviving combination only once across terms before
restoring its multiplicity.}

\textcolor{black}{To see how the engine enumerates the result, return to the chain
$f(r,s)\land g(s,t)$. Let $R$, $S$, and $T$ denote the distinct members that pass their
single-input predicates. For each $s\in S$, let $R_s$ contain its partners in $R$ that
satisfy $f(r,s)$ and $T_s$ its partners in $T$ that satisfy $g(s,t)$. The surviving
combinations are}
\begin{equation}
  \mathcal F(Q)=\biguplus_{s\in S}
    \bigl(R_s\times\{s\}\times T_s\bigr).
  \label{eq:opt-factorization}
\end{equation}
\textcolor{black}{Each such triple contributes the product of its three members'
multiplicities to the SQL result.}

For this chain, the number of distinct members in these domains and the size of their full
Cartesian candidate space are, respectively,
\begin{equation}
\begin{split}
  S_{\mathrm{members}}&=|R|+|S|+|T|,\\
  N_{\times}&=|R|\,|S|\,|T|.
\end{split}
  \label{eq:opt-factor-size}
\end{equation}
\textcolor{black}{The two edges have at most $|R||S|+|S||T|$ distinct pair-request
keys. The engine still pays for the pairs it tests, the relationships it stores, and the rows
it emits. When an equijoin produces few matches per key, there are fewer candidate tuples to
prune, and maintaining the graph may cost more than enumerating those matches directly.}
\par}

\subsection{\texorpdfstring{\textcolor{black}{Optimizing Semantic Predicate Evaluation}}{Optimizing Semantic Predicate Evaluation}}
\label{sec:opt-region}

{\color{black}
\textcolor{black}{Semantic filter pull-up (Section~\ref{sec:opt-pullup}) can bring predicates from different
join inputs into a single filter node above the join. Their evaluation order determines which
LLM calls the node can skip for each row. It can stop evaluating a conjunction at the first
false answer or a disjunction at the first true answer.
To choose the next predicate for each row, \swan{} extends Larch-Sel's learned
ordering~\cite{larch} in two ways. It spreads the estimated cost of a call across the rows
that can reuse its answer and calibrates pass probabilities using answers observed during the query.}

\subsubsection{\texorpdfstring{\textcolor{black}{Multiplicity-Aware Semantic Predicate Ordering}}{Multiplicity-Aware Semantic Predicate Ordering}}
\label{sec:opt-runtime}
Input multiplicity changes how many candidate rows benefit from one LLM call. For example,
suppose one tuple $r$ joins 10 tuples with distinct $s$ inputs under $f(r)\land g(s)$.
Evaluating $f(r)$ once supplies an answer for all 10 candidates, whereas evaluating their
$g(s)$ predicates can require 10 distinct calls. If $f(r)$ is false, all 10 candidates are
rejected; their unsent $g(s)$ requests can be skipped when no other unresolved row needs them.
Thus, predicates with similar call costs and predicted pass probabilities can still differ
in their cost per candidate row. \swan{} therefore amortizes inference cost using average
input multiplicity when choosing the next predicate. It also accounts for completed answers
and queued or in-flight requests that can be reused without another call.

The ordering routine combines predicted pass probabilities with estimated inference costs.
Let $N$ be the number of candidate row occurrences ingested by the current AI region so far
and $D_i$ the number of distinct input keys observed for predicate $i$ in those rows. Both are runtime counts. The average input
multiplicity for predicate $i$ is $\bar m_i=\max(1,N/D_i)$, measuring how many rows share
one distinct input on average. Input keys use the column values read by each predicate.
For example, if 100 joined rows contain 10 distinct values of \texttt{R.text}, a predicate
reading only \texttt{R.text} has $\bar m_i=10$. A predicate reading both \texttt{R.text} and
\texttt{S.text} may instead see 100 distinct input pairs, giving $\bar m_i=1$. Repetition can
arise from join fan-out or duplicate column values within a table. For an unresolved, valid
request of predicate $i$ on row $x$, we model its additional inference cost as
\begin{equation}
  \widehat c_i(x)=
  \begin{cases}
    0, & \text{queued or in flight},\\
    c_i(x)/\bar m_i, & \text{not yet queued},
  \end{cases}
  \label{eq:opt-shared-cost}
\end{equation}
where $c_i(x)$ estimates the cost of a fresh call from prompt length and image size. The input
multiplicity is an average over observed inputs; an individual key may occur more or less
often. Zero denotes no additional LLM call, although a row may still wait for the answer.
Completed answers are applied before choosing another predicate. The per-row ordering routine
from Section~\ref{sec:opt-prior-order} uses $\widehat c_i(x)$ in place of $c_i(x)$ in its
expected-cost calculation. For $f_1(x)\land f_2(x)$, it compares
$\widehat c_1(x)+p_1(x)\widehat c_2(x)$ with
$\widehat c_2(x)+p_2(x)\widehat c_1(x)$ to choose the first predicate, where $p_i(x)$ is its
predicted pass probability. The same adjusted costs guide ordering of larger expressions.
Pending choices are reconsidered before dispatch, and a request is submitted only if an
unresolved row still selects it. 
% \textcolor{black}{With a pushed-down \texttt{LIMIT},
% the AI region evaluates rows in bounded waves. Before starting another wave, it checks
% whether enough rows have qualified to satisfy the limit.}

\subsubsection{Query-Local Calibration}
\label{sec:opt-calibration}
\textcolor{black}{To train the selectivity model, \swan{} pairs features derived from the
predicate and input embeddings with the observed Boolean answer. The engine buffers recent examples
and trains on them periodically (by default the system has  20 LLM concurrency and training happens every 60 completed predicate evaluations). Query-local calibration uses each valid answer
to adjust the predicate's predicted pass probabilities, even between training steps.}

\textcolor{black}{A cold selectivity model predicts a pass probability of $0.5$ for every predicate.
Consider two predicates with the same effective cost in a conjunction. Suppose one passes on only four of its
first twenty inputs and the other passes on ten. Trying the first predicate earlier can save calls to the
second because a single rejection settles the conjunction. As answers arrive, \swan{} compares each
predicate's pass rate in this query with what the model predicted for those same inputs.
For predicate $i$, let $j$ index the $n$ requests that have returned valid answers.
We write $p^{\mathrm{sent}}_{ij}$ for the model's uncalibrated pass probability when request $j$
was issued and $p_i(x)$ for its current uncalibrated prediction for input $x$.
If $k$ of the $n$ answers are true, Laplace
smoothing~\cite{laplace1774memoire,provost2000well} adds one virtual pass and one virtual failure, giving the
estimated pass rate $(k+1)/(n+2)$.} We use
$\operatorname{logit}(p)=\log(p/(1-p))$ and $\sigma(z)=1/(1+e^{-z})$. For $n>0$ and a parameter
$\tau>0$, the offset and calibrated probability are
\begin{equation}
  \begin{aligned}
    \delta_i &= \operatorname{logit}\!\left(\frac{k+1}{n+2}\right)
      - \frac{1}{n}\sum_{j=1}^{n}\operatorname{logit}(p^{\mathrm{sent}}_{ij}),\\
    \widetilde p_i(x) &= \sigma\!\left(\operatorname{logit}(p_i(x))
      + \alpha_n\delta_i\right),\quad \alpha_n=\frac{n}{n+\tau}.
  \end{aligned}
  \label{eq:opt-calibration}
\end{equation}
\textcolor{black}{$\alpha_n$ controls how much of the correction to apply, and
$\delta_i$ gives its size and direction. With the default setting of $\tau=20$ in \swan{},
$\alpha_n$ approaches one as more answers arrive.
If the model's mean predicted log-odds agree with the observed log-odds of passing,
$\delta_i$ is near zero, so calibration has little effect even after many answers.
Calibration lowers pass probabilities when the model consistently overestimates how often
a predicate passes and raises them when it underestimates that rate. Either adjustment
preserves the model's ranking of inputs for that predicate. The sigmoid $\sigma$ converts the
adjusted log-odds back to a pass probability.} The ordering
routine in Section~\ref{sec:opt-runtime} uses $\widetilde p_i(x)$ in place of $p_i(x)$ in its
expected-cost calculation to choose the next predicate.

\textcolor{black}{Calibrated probabilities also guide execution under a pushed-down \texttt{LIMIT} (e.g., WHERE \texttt{ai\_filter} LIMIT 10), SWAN-AISQL uses calibrated pass probabilities $\widetilde p_i(x)$ to decide how many rows to evaluate concurrently. Too few in-flight rows add round trips, while too many waste LLM calls. The AI region sums the pass probabilities of in-flight rows to estimate how many will qualify. For a conjunction, it multiplies each row's estimated pass probabilities across its unresolved predicates. It issues requests for later rows while the expected count is below the remaining limit. This decision depends on calibration. A uniform estimate of 0.5 targets roughly two in-flight rows per remaining result, compared with ten at a 10\% pass rate. We note that a single-predicate region skips model training (since no reordering) and uses the smoothed pass rate $(k+1)/(n+2)$ of its answers so far.}

\par}

\subsection{\textcolor{black}{Provider Prefix Caching}}
\label{sec:opt-correctness}
\label{sec:opt-prefix}

{\color{black}
Distinct requests can begin with the same instruction and semantic inputs. Provider prefix
caching reuses processing of this common leading content, reducing input-token charges and
potentially prefill latency. Each request still needs its own answer. \swan{} uses query
execution state to decide whether expected reuse justifies a paid cache write and coordinates requests with cached prefix.

In a factorized join, remaining pair requests involving a member's live partners provide
opportunities to reuse that member's leading prompt content. An AI region uses predicate order
and pass probabilities to estimate later evaluations that read the same leading input. These
estimates guide the write decision. Declaring a prefix preserves prompt content and order;
reuse requires identical leading content and compatible model settings, instructions, and
response contracts. Consider requests with an identical prefix of $L$ tokens and possibly different suffixes.
Let $r$ be the expected number of requests after the first, $p$ the standard input price per
token, and $w,h$ the write and read multipliers. Assuming the first request writes the prefix
and later requests read it successfully before expiration, the expected total prefix charges are
\begin{equation}
\begin{split}
  C_{\mathrm{plain}}&=(1+r)Lp,\\
  C_{\mathrm{cache}}&=(w+rh)Lp.
\end{split}
\end{equation}
For $h<1$, the write reduces expected prefix charges when
\begin{equation}
  r>\frac{w-1}{1-h}.
  \label{eq:opt-cache}
\end{equation}
Using OpenAI's published rates of $w=1.25$ for cache writes and $h=0.1$ for
cached reads~\cite{openai_prompt_caching}, a second request that reads the full prefix
($r=1$) repays the write premium. Once a prefix meets the provider's size and support
requirements, \swan{} selects a new paid write only when its estimated reuse exceeds this
threshold.

When a write is selected, requests sharing that exact prefix wait for it to finish before
issuing reads. These waiters hold no slot in the shared LLM concurrency limit, leaving capacity
available for requests with other prefixes. The client monitors expiration and provider-reported
cached tokens, reverting to plain requests when caching is unsupported or ineffective.
\par}

\section{Evaluation}
\label{sec:eval}

% Queue Table 2 for the page with the SemBench results.
\begin{table*}[t]
  \color{black}
  \captionsetup{labelfont={bf,color=black},textfont={bf,color=black}}
  \centering
  \footnotesize
  \renewcommand{\arraystretch}{0.95}
  \setlength{\tabcolsep}{3pt}
  % Timings: SWAN-AISQL/aisql-bench/replays_20261212.json and SWAN_bench/results/gpt-5.6-luna/replays_20261212.json, passes 1--3.
  \newcommand{\replaytime}[2]{\textcolor{black}{#1\,\(\pm\)\,#2}}
  \newcommand{\replaytimev}[2]{\textcolor{black}{#1\,\(\pm\)\,#2}}% a cell updated to the replays of December 2026
  \caption{Main results across three benchmarks. \textcolor{black}{Every quality, call, cost, and timing cell gives the mean $\pm$ sample standard deviation across three offline replays.} Bold and underlining mark the best and
    second-best distinct values per workload. HybridBench references come from PLOP
    with semantic rewrites and final limits disabled.}
  \label{tab:main-results}
  % Use the primitive to read row fragments between alignment rules.
  \makeatletter
  \let\inputbenchmarkrows\@@input
  \makeatother
  \begin{tabular*}{\textwidth}{@{\extracolsep{\fill}}llrrrrrr@{}}
    \toprule
    Benchmark & System & Queries & Quality & Calls & Cost (\$) & Avg. latency (s) & Benchmark time (s) \\
    \midrule
    \inputbenchmarkrows experiments/ablation/tables/swan2.tex
    \midrule
    \inputbenchmarkrows experiments/ablation/tables/sembench.tex
    \midrule
    \inputbenchmarkrows experiments/ablation/tables/hybrid.tex
    \bottomrule
  \end{tabular*}
\end{table*}

{\color{black}
\textcolor{black}{We compare \swan{} with five systems on three benchmarks.
We measure LLM requests, inference cost, latency, and quality.}

\subsection{Experimental Setup}
\label{sec:eval-setup}
\setlength{\listisep}{0pt}
\textbf{Systems.} We compare \swan{} with five other systems.
\begin{itemize}
  \item \textbf{\swan{}} is our proposed \aisql{} engine, integrated into a pinned
        DuckDB~2.0 build.
  \item \textbf{LOTUS}~\cite{lotus} 1.2.4 provides a DataFrame API.
  \item \textbf{BlendSQL}~\cite{blendsql} \textcolor{black}{0.1.30} extends SQL with LLM operations.
  \item \textbf{Palimpzest}~\cite{palimpzest} 1.5.3 plans semantic pipelines.
        We use its Abacus optimizer~\cite{abacus} with its default MaxQuality policy.
  \item \textbf{Sema}~\cite{qi2026sema} extends DuckDB with semantic filters and projections expressed in SQL.
  \item \textbf{PLOP-DP}~\cite{plop} is the cost-based configuration of PLOP's
        optimizer for semantic filter placement.
\end{itemize}

\textbf{Workloads.} \textcolor{black}{Benchmarks cover structured data, text,
and images.}
\begin{itemize}
  \item \textbf{\swanbench{}}~\cite{swan,swan2} \textcolor{black}{uses 120 questions
        over BIRD databases~\cite{bird}. The queries infer masked attributes, with
        the original values as ground truth. By default, selected large tables are
        sampled to a target of 10,000 rows. It duplicates selected entities
        so that they occur twice on average.}
  \item \textbf{SemBench}~\cite{sembench} uses the published base scales.
        \textcolor{black}{We run ten MOVIE queries at scale 2,000, fourteen ECOMM
        queries at scale 500, and eleven MMQA queries at scale 200.}
  \item \textbf{HybridBench} \textcolor{black}{is a benchmark proposed in PLOP~\cite{plop}. It combines semantic operators with relational filters and
        multiway joins over DataAgentBench and TPC-H data.}
\end{itemize}

\textbf{Coverage.} We evaluate all six systems on \swanbench{}, MOVIE, and
HybridBench, and four on ECOMM and MMQA, as neither
Sema nor PLOP-DP accepts image inputs.

\textbf{Execution settings.} \textcolor{black}{\textcolor{black}{We run the benchmarks on a MacBook Air (Apple M5), using OpenAI's
\texttt{gpt-5.6-luna} with 20 concurrent requests per system.} To estimate predicate selectivity, \swan{} computes embeddings
locally on the CPU using \texttt{all-MiniLM-L6-v2} for text and
\texttt{clip-ViT-B-32} for images.}
\textcolor{black}{Each \swan{} query starts in a fresh process with an empty
response cache and an untrained selectivity predictor. The predictor initially assigns a
pass probability of 0.5 and learns from answers as they arrive. LOTUS and PLOP-DP also
start each query with empty response caches.} \textcolor{black}{BlendSQL reuses map results. We use Sema's default settings, which disable
the filter multiplexer.}

\textbf{Reproducibility.} \textcolor{black}{A shared replay cache stores each
recorded LLM request with response, token usage, and latency.
\textcolor{black}{For Table~\ref{tab:main-results}, we replay each workload offline three times.
Each run executes the queries of a system sequentially.}
A local proxy returns each cached response after the delay recorded for that request.}
% Each system schedules its own requests.
 % so the delays of concurrent requests overlap.
% \textcolor{black}{Quality, calls, and cost come from the same three replays.}
% \textcolor{black}{Benchmark harnesses, replay instructions, and per-query results are at
% \url{https://github.com/ZhaoFuheng/SWAN-AISQL}.}

\textbf{Metrics.} We average per-query quality, assigning failed
executions a score of zero. \textcolor{black}{Most quality scores are identical across replays
because the global replay cache returns the same response for each repeated LLM request.
With \texttt{LIMIT} and no \texttt{ORDER BY}, a query can return different qualifying rows
depending on which requests finish first, so its score can vary.} We sum LLM requests at the replay proxy and compute total
inference cost from recorded charges. Average query
latency is the mean per-query wall-clock time, and benchmark completion time is their sum.
\par}

{\color{black}
\captionsetup{labelfont={bf,color=black},textfont={bf,color=black}}
\subsection{Main Results}
\label{sec:eval-results}
\textcolor{black}{We report means over the three replays and round workload request totals to the nearest whole request.}
As shown in Table~\ref{tab:main-results}, \swan{} ranks among the top two for
answer quality on four of the five workloads. It issues the fewest LLM
requests on four workloads and has the lowest inference cost on two. It leads in
both average query latency and benchmark completion time on \textcolor{black}{three} of the five
workloads. \textcolor{black}{On \swanbench{}, \swan{} ranks second in answer quality (with .001 quality difference) and achieves a \textcolor{black}{$1.26\times$ speedup over BlendSQL}, the fastest baseline. On MOVIE \textcolor{black}{and ECOMM}, \swan{} achieves the highest answer quality and ranks second to BlendSQL in average query latency. On HybridBench, it matches PLOP-DP's
answer quality with 17.5\% fewer LLM requests and \textcolor{black}{17.8\%} lower average query latency.}

% Queue the full-width figure before the page with its HybridBench discussion.
\begin{figure*}[t]
  \color{black}
  \captionsetup{labelfont={bf,color=black},textfont={bf,color=black}}
  \centering
  \includegraphics[width=0.86\textwidth]{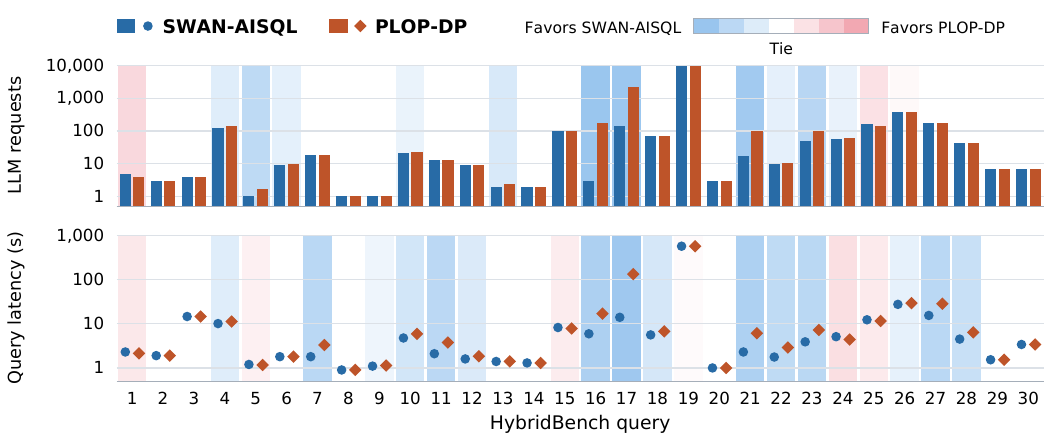}
  \caption{\textcolor{black}{Mean LLM requests and latency per HybridBench query over three replays.} Both vertical axes are logarithmic. Blue shading favors \swan{},
    and red favors PLOP-DP. Darker shading indicates a larger relative gap.}
  \Description{Grouped request-count bars above latency markers, with circles for \swan{}
    and diamonds for PLOP-DP. Each panel shades query columns according to which system
    has the lower value.}
  \label{fig:hybrid-calls}
\end{figure*}

\subsubsection{\swanbench{}}
\label{sec:eval-swan2}
As shown in Table~\ref{tab:main-results}, \swan{} has the fewest LLM requests and the lowest average latency (\textcolor{black}{13.79}\,s versus \textcolor{black}{17.31\,s for BlendSQL}, the next fastest system).
Palimpzest with Abacus MaxQuality leads in mean quality by 0.001 and averages \textcolor{black}{43.05}\,s per query.
\swan{} uses \textcolor{black}{73.8\%} fewer requests than Palimpzest.
\swan{} issues \textcolor{black}{18,551} requests (\textcolor{black}{\$1.99}), \textcolor{black}{27.6\%} fewer than PLOP-DP
(\textcolor{black}{25,636}), the closest baseline by request count.

In 12 top-$N$ queries, \texttt{ORDER BY} and \texttt{LIMIT} select rows using relational attribute, The race-date
query (Listing~\ref{lst:challenge-sql}) ranks pre-2000 races with recorded results
by year and round. \swan{} applies \texttt{LIMIT 5} before asking the LLM for
their dates. Another 12 queries accept any $k$ qualifying rows. A query asking for
three distinct Formula~1 circuits in the Southern Hemisphere uses \texttt{LIMIT 3}
without ordering, so \swan{} can stop once three circuits qualify. Together, these
24 of 120 queries account for \textcolor{black}{84.3\%} of the net request savings over PLOP-DP.

\swanbench{} also tests CTE reuse. For example,
\par\noindent\begin{minipage}{\columnwidth}
\begin{lstlisting}[style=sqlblock,basicstyle={\ttfamily\footnotesize\color{black}},aboveskip=3pt,belowskip=3pt]
WITH p AS (SELECT ... FROM Player WHERE weight >= 200),
grp AS (... FROM p WHERE ai_filter(...)) -- born 1990-1995
SELECT COUNT(*) FROM grp
WHERE height > (SELECT AVG(height) FROM grp);
\end{lstlisting}
\end{minipage}\par\noindent
\swan{} inlines \texttt{grp} in the average-height subquery and the outer count.
Each copy filters by birth year before inferring heights. Compared with PLOP-DP,
\swan{} issues 245 versus 251 requests for this query and \textcolor{black}{an average of 1,142 versus \textcolor{black}{1,230}
across the eight CTE-reuse queries combined.}

\subsubsection{SemBench}
\label{sec:eval-sembench}
{\color{black}
\textbf{MOVIE.} \swan{} achieves the highest answer quality.
PLOP-DP is competitive in LLM calls. It issues \textcolor{black}{19,199} calls compared to \textcolor{black}{18,760} for \swan{}. PLOP-DP averages \textcolor{black}{164}\,s per query, compared with \textcolor{black}{148}\,s for \swan{}. The review joins show where the two systems differ. Q5 and Q6 each
ask for ten matches. \textcolor{black}{On Q5, \swan{} issues 23 requests versus an average of 151.7 for PLOP-DP. On Q6, the counts are 23 and 152.7, respectively.} LOTUS issues 65,536 requests on Q5 and another
65,536 on Q6. Across MOVIE, LOTUS issues $10.7\times$ as many requests as \swan{}. On Q7, which has no
limit, \textcolor{black}{\swan{} and PLOP-DP both average 16.2k requests. Palimpzest issues 65.5k on Q7, and Sema issues 65.0k requests, accounting
for most of their 70-78k requests across MOVIE.}

\textbf{ECOMM.} \textcolor{black}{BlendSQL is the closest baseline to \swan{} in answer
quality (0.773 versus 0.832). It has the lowest average query latency (69.98\,s versus
87.01\,s for \swan{}), the fewest requests (14,116 versus 15,746), and the lowest cost (\$5.76).} Two outfit queries, Q10 and Q11, account for 2,237 of the 2,448
requests that \swan{} saves over Palimpzest across ECOMM. On the four-item
outfit join Q11, \swan{} issues 1,862 requests, compared with 2,607 for
Palimpzest and 4,071 for LOTUS. Across the suite, \swan{} costs \$6.74 versus
\textcolor{black}{\$13.40} for Palimpzest. LOTUS scores 0.639 and \textcolor{black}{costs less than \swan{} (\$6.41)},
even though \swan{} uses 11.6\% fewer requests. \textcolor{black}{Per 1k requests, the average inference cost is \$0.43 for \swan{} and \$0.36 for LOTUS.} \swan{}'s filter
responses include an explanation in the \texttt{reasoning} field
(Section~\ref{sec:interface-functions}).

\textbf{MMQA.} \swan{} has the lowest average query latency (\textcolor{black}{114.42}\,s), but
BlendSQL, Palimpzest, and LOTUS achieve higher mean answer quality. Q6a illustrates the quality gap. It asks which airlines fly to Frankfurt. \textcolor{black}{All three baselines} score 1.0 on Q6a,
compared with 0.67 for \swan{}. Most of the difference in request
counts comes from Q7, which matches airlines
to images of their logos. Palimpzest issues 40k requests on Q7 \textcolor{black}{and BlendSQL issues 27k,} versus 13k
for \swan{}.
\par}

\subsubsection{HybridBench}
\label{sec:eval-agentbench}
\textcolor{black}{Figure~\ref{fig:hybrid-calls} compares the two fastest systems
on HybridBench. \swan{} averages \textcolor{black}{24.31}\,s per query and PLOP-DP averages \textcolor{black}{29.59}\,s,
as shown in Table~\ref{tab:main-results}. Matching requests receive the same recorded
answer in both engines because \swan{} uses PLOP-DP's prompt text and answer-format
instructions for semantic operators.
The other four baselines replay responses recorded for their own requests, as each
system constructs its prompts through its native semantic operators.}

In this benchmark, the ground truth is PLOP's output with semantic rewrites
and final limits disabled. We order limits on semantic inputs by key. Unlimited
queries use row-multiset F1. An unordered limit $k$ accepts $\min(k,|R|)$ rows from
the reference multiset $R$. For example, with Q2's \texttt{LIMIT 3}, different outputs
can score 1.0 if each contains three rows drawn from $R$.
Both systems score 1.0 on all 30 queries,
as shown in Table~\ref{tab:main-results}. \swan{} issues \textcolor{black}{11.0k} requests versus
\textcolor{black}{13.3k} for PLOP-DP, at inference costs of \$0.28 and \textcolor{black}{\$0.36}, respectively. \textcolor{black}{Averaged across the same three replays as Table~\ref{tab:main-results},
\swan{} uses fewer calls than PLOP-DP on 11 queries and more on three, as shown in
Table~\ref{tab:hybrid-query-details}. The two systems tie on the remaining \textcolor{black}{16}.} Q19 accounts for 86.7\% of \swan{}'s calls, with 9,537 requests in each system.
It joins line items to orders and suppliers, then cross joins the result with a
separate customer sample. Semantic filters screen line items for fulfillment
problems and customers for escalation risk.

\begin{table}[t]
  \color{black}
  \centering
  \small
  \setlength{\tabcolsep}{4pt}
  \setlength{\fboxsep}{0.7pt}
  \definecolor{HybridBlue}{HTML}{99C5EE}
  \definecolor{HybridRed}{HTML}{F2A8B2}
  \newcommand{\hybridmetric}[3]{%
    \colorbox{#1}{\makebox[3em][r]{#2}\,/\,\makebox[3em][l]{#3}}}
  \caption{\textcolor{black}{HybridBench queries with different mean call counts (\swan{} / PLOP-DP).} Bold marks the lower value.}
  \label{tab:hybrid-query-details}
  \makeatletter
  \let\inputhybridrows\@@input
  \makeatother
  \begin{tabular}{@{}lcc@{}}
    \toprule
    Query & LLM calls & Latency (s) \\
    \midrule
    \inputhybridrows experiments/ablation/tables/hybrid_queries.tex
    \bottomrule
  \end{tabular}
\end{table}

\phantomsection\label{sec:eval-cases}

% Queue the figure before the page with the representation results.
\begin{figure*}[t]
  \centering
  \includegraphics[width=\textwidth]{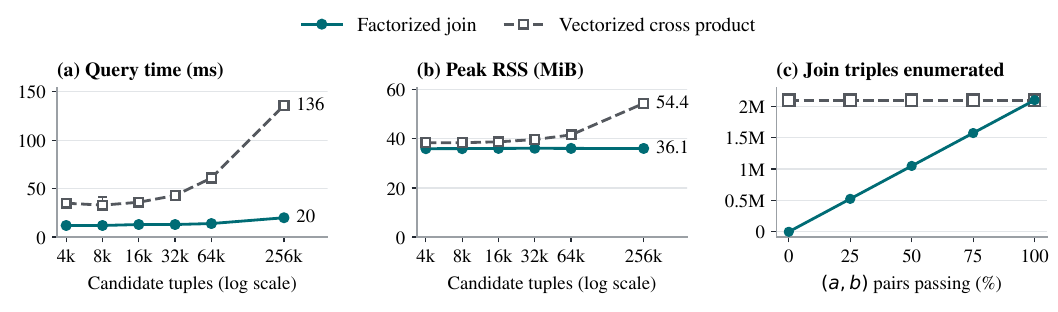}
  \caption{Factorized execution of a three-way \texttt{COUNT(*)} join.
    \textcolor{black}{(a) Query time and (b) peak memory when all pairs pass.
    (c) Triples enumerated as the $(a,b)$ pass rate varies.}}
  \Description{Time and peak memory grow more slowly for the factorized join.
    The vectorized cross product enumerates about 2 million triples at every pass rate.
    The factorized join enumerates zero triples when all pairs fail the first predicate,
    about 1 million when half pass, and the full cross product when all pass.}
  \label{fig:ablation-representation}
\end{figure*}

\begin{lstlisting}[style=sqlblock,float=t,captionpos=t,basicstyle={\ttfamily\footnotesize\color{black}},
caption={HybridBench query sketches. \texttt{sample} contains sampled customers,
\texttt{order\_items} joins line items to orders, and \texttt{supplier\_geo} joins
suppliers to nations and regions.},label={lst:hybrid-query-shapes}]
-- Q16 and Q25
WITH p AS (... FROM part WHERE ai_filter(...)),
     c AS (... FROM sample WHERE ai_filter(...))
SELECT ... FROM order_items JOIN p ON ...
JOIN c ON ai_filter(...);  -- customer fields
-- Q17
WITH o AS (... FROM orders WHERE ai_filter(...)),
     c AS (... FROM sample WHERE ai_filter(...))
SELECT ... FROM o JOIN lineitem ON ...
JOIN part_supplier ON ...
JOIN c ON ai_filter(...);  -- customer fields
-- Q21
WITH b AS (... FROM business WHERE ai_filter(...)),
     cat AS (... FROM b, LATERAL UNNEST(...))
SELECT ... FROM cat JOIN b ON ...
JOIN reviews ON ... JOIN tips ON ...;
-- Q26
WITH o AS (... FROM order_items WHERE ai_filter(...)),
     p AS (... FROM part WHERE ai_filter(...)),
     s AS (... FROM supplier_geo WHERE ai_filter(...)),
     c AS (... FROM sample WHERE ai_filter(...)),
     ps AS (... FROM partsupp JOIN p ... JOIN s ...)
SELECT ... FROM o JOIN ps ON ... JOIN p ON ...
JOIN s ON ... CROSS JOIN c;
\end{lstlisting}

Q16, Q17, and Q21 account for 98.0\% of net request savings and \textcolor{black}{84.6\%} of benchmark
time savings over PLOP-DP, as shown in Figure~\ref{fig:hybrid-calls}. Their SQL
shapes are shown in Listing~\ref{lst:hybrid-query-shapes}. On Q16 and Q17, both
engines match the empty reference results. On Q16, all three parts that survive the joins
fail the semantic filter. \swan{} skips customer checks and issues three
requests versus 172 for PLOP-DP. On Q17, shared customer rejections let
\swan{} skip most order checks. \textcolor{black}{It averages \textcolor{black}{145.3} requests versus 2,178 for PLOP-DP.}
Q17’s final join predicate depends only on customer fields, so it can be evaluated once per customer before the join. Sema keeps the predicate inside its nested-loop join and checks the same customer again for each additional line item. This join accounts for roughly 217~thousand of Sema’s 221~thousand requests.
On Q21, a lateral \texttt{UNNEST} rewrite lets joins prune businesses before
the credit-card check. \swan{} issues 17 requests versus 100 for PLOP-DP,
and both return the same 2,712 rows.

On Q1, \swan{} issues five requests versus four for PLOP-DP.
PLOP-DP skips the fourth book's request because its missing author makes the
concatenated prompt \texttt{NULL}. \swan{} substitutes an empty string for
the missing author and sends a prompt with the title. For this form of prompt,
\swan{} skips inference only when all fields are \texttt{NULL}
(Section~\ref{sec:interface-functions}).

Q25 shares Q16's join structure, as shown in Listing~\ref{lst:hybrid-query-shapes},
and applies two customer predicates, one in a CTE and one in the join condition.
\textcolor{black}{PLOP-DP evaluates the more selective CTE filter first. Of the 100 customers it checks,
only 40 need the join predicate. With three part checks, this gives the minimum
of 143 requests for a fixed predicate order. \swan{} initially favors the shorter
join prompt because both filters start with the same estimated pass probability.
It issues 162 requests in each replay, 19 more than PLOP-DP.}
Q26 joins air-shipment line items to parts and suppliers and cross joins the
result with qualifying customers. \textcolor{black}{With equal initial pass estimates,
\swan{} favors the shorter order prompt, so it can check an order before the supplier
filter eliminates its line items. In each replay, \swan{} issues 391 requests and
PLOP-DP issues 389. Mean latency is \textcolor{black}{27.5}\,s for \swan{} and \textcolor{black}{29.3}\,s for PLOP-DP.}

\subsection{Ablation Studies}
\label{sec:eval-ablation}
We measure how factorization affects execution, how multiplicity-aware
semantic predicate ordering changes request counts, and how provider prefix caching reduce costs. 

% Each run starts a fresh process on an Apple M5 with
% one DuckDB thread and a concurrency limit of 20.

% In the first two studies, a mock model gives each prompt a fixed
% answer. We check that each row appears the same number of times with the
% optimization on and off. 

\subsubsection{Factorized Execution}
We count the triples that pass both semantic filters in a three-table query.
\textcolor{black}{We compare the factorized join with DuckDB's vectorized cross product. An AI region then evaluates the predicates and reuses answers to identical requests.}
\par\nobreak\noindent\begin{minipage}{\columnwidth}
\begin{lstlisting}[style=sqlblock,basicstyle={\ttfamily\footnotesize\color{black}},aboveskip=3pt,belowskip=3pt]
SELECT COUNT(*) FROM a, b, c
WHERE ai_filter('edgeAB? ' || a.x || ' ' || b.y)
  AND ai_filter('edgeBC? ' || b.y || ' ' || c.z);
\end{lstlisting}
\end{minipage}\par\noindent
We grow the join from 4,096 to about 262~thousand candidate tuples by adding rows to
\texttt{c} that repeat its semantic inputs. \textcolor{black}{The mock accepts
every pair in this sweep. At each size, both plans count all candidate triples
and issue exactly 512 semantic requests.}

\textcolor{black}{As shown in Figure~\ref{fig:ablation-representation}(a)--(b),} the gap is largest at the
highest join size. At about 262~thousand candidates, median query time is 20\,ms with the
factor graph versus 136\,ms with the \textcolor{black}{vectorized cross product}. Median peak process
memory is 36.1 versus 54.4\,MiB. The factor graph computes the count directly
from its compact representation. \textcolor{black}{The cross product emits individual tuples, and the downstream AI region does additional works.} When both paths materialize
all 32k output tuples, the factor graph takes 44 versus 135\,ms at the
same request count.
\textcolor{black}{To measure the effect of rejection propagation, we vary the fraction of the 128 rows in $b$ that match all 64 rows in $a$.
The other $b$ rows have no match in $a$, and every $(b,c)$ pair passes.
With 256 rows in $c$, the vectorized cross product enumerates 2~million triples at every pass rate, as shown in Figure~\ref{fig:ablation-representation}(c).
Its AI region looks up both predicate inputs for each triple, for a total of about 4.2~million local lookups.
The factorized join drops a $b$ row's pairs with $c$ as soon as it has ruled out every match in $a$ for that row.
At a 50\% pass rate, the graph checks 8k $(a,b)$ pairs and 16k $(b,c)$ pairs and enumerates only the roughly 1~million surviving triples.}

\subsubsection{Multiplicity-Aware Semantic Predicate Ordering}
We compare runs with the multiplicity adjustment enabled and disabled.
% A failed account check rejects all events for that account, and a failed event
% check rejects just that event.
\par\nobreak\noindent\begin{minipage}{\columnwidth}
\begin{lstlisting}[style=sqlblock,basicstyle={\ttfamily\footnotesize\color{black}},aboveskip=3pt,belowskip=3pt]
SELECT e.id FROM events e JOIN accounts a
  ON e.account_id = a.id
WHERE ai_filter('event key ' || e.k)
  AND ai_filter('account eligibility status ' || a.k);
\end{lstlisting}
\end{minipage}\par\noindent
We use the same 16,384 events in every case. The \emph{E/A Ratio} in
Table~\ref{tab:ablation-multiplicity} is the number of events per account. For example, a ratio of 4 gives 4,096 accounts. We report medians over three paired runs per ratio and show percentage reductions relative to Off. Both filters target 50\% pass rate. Among distinct inputs, 50.6\% of event keys
pass, and account pass rates range from 49.6\% to 52.3\%.
We fix both predicted pass probabilities at 0.5 and disable online learning
in both settings to isolate the effect of the multiplicity adjustment.

The adjustment uses the average number of rows per input for each predicate.
At 4 events per account, it compares the full cost of an event check with
one-quarter of the cost of an account check. The account check has the lower
cost per row and goes first. The 4k account checks leave 2k
passing accounts and 8k events to check. With the adjustment
disabled, \swan{} can start event checks before the account verdict arrives.
Median requests fall from 20.2k to 12.4k, as shown in
Table~\ref{tab:ablation-multiplicity}.
At 64 events per account, median requests fall from 10.8k to 8.4k.
Both settings skip later event checks once a shared account rejection arrives.
At the higher ratios, there are fewer accounts that can incur early event
checks, so changing the order saves fewer requests.

\begin{table}[!htbp]
\color{black}
\centering
\small
\setlength{\tabcolsep}{2pt}
\caption{Multiplicity-aware semantic predicate ordering.}
\label{tab:ablation-multiplicity}
\begin{tabular}{@{}rrrrrrrr@{}}
\toprule
 & & \multicolumn{3}{c}{LLM calls} & \multicolumn{3}{c}{Query time (ms)} \\
\cmidrule(lr){3-5}\cmidrule(l){6-8}
E/A Ratio & \shortstack[r]{Account\\pass rate} & Off & On & Reduction & Off & On & Reduction \\
\midrule
4 & \(50.6\)\% & 20,235 & 12,380 & \(38.8\)\% & 2,868 & 1,767 & \(38.4\)\% \\
8 & \(52.3\)\% & 18,316 & 10,624 & \(42.0\)\% & 2,608 & 1,522 & \(41.6\)\% \\
16 & \(50.4\)\% & 16,548 & 9,280 & \(43.9\)\% & 2,352 & 1,312 & \(44.2\)\% \\
32 & \(50.6\)\% & 13,579 & 8,800 & \(35.2\)\% & 1,924 & 1,255 & \(34.8\)\% \\
64 & \(49.6\)\% & 10,798 & 8,384 & \(22.4\)\% & 1,529 & 1,187 & \(22.4\)\% \\
\bottomrule
\end{tabular}
\end{table}

\subsubsection{Provider Prefix Caching}
We evaluate the policy in Section~\ref{sec:opt-prefix} on all 100 reports from
the GovReport~\cite{huang2021govreport}. For each report, the query
asks whether it cites a law, mentions a deadline, and quantifies a risk. A cross join pairs each report with each question. The three
\texttt{ai\_filter} calls share the report as their prompt prefix.
\par\nobreak\noindent\begin{minipage}{\columnwidth}
\begin{lstlisting}[style=sqlblock,basicstyle={\ttfamily\footnotesize\color{black}},aboveskip=3pt,belowskip=3pt]
SELECT d.id, q.question
FROM govreport d CROSS JOIN questions q
WHERE ai_filter(d.report || ' Question: ' || q.question);
\end{lstlisting}
\end{minipage}\par\noindent
We use the first 8,000 characters of each report. We run the query twice,
first with \swan{}'s prefix cache writes disabled and then with writes enabled. Each run sends the same 300 requests to OpenAI's Responses API in explicit caching mode. The disabled run sends no cache breakpoints.
We compute inference costs from the reported token counts and prices. With writes enabled, each report prefix incurs one write and serves two reads.
At the same request count, input charges fall by 51.3\% and total inference
costs fall by 43.0\%, as shown in Table~\ref{tab:ablation-prefix}. Query time
is similar, at 23.38\,s with writes disabled and 22.99\,s with writes enabled.

\begin{table}[!htbp]
\color{black}
\centering
\small
\setlength{\tabcolsep}{3pt}
\caption{\swan{} prefix caching on GovReport.}
\label{tab:ablation-prefix}
\begin{tabular}{@{}lrrrrrr@{}}
\toprule
Cache writes & Calls & Written & Read & Input (\$) & Total (\$) & Time (s) \\
\midrule
Off & 300 & 0 & 0 & 0.095077 & 0.117757 & 23.38 \\
On & 300 & 157,661 & 315,322 & 0.046262 & 0.067140 & 22.99 \\
\bottomrule
\end{tabular}
\end{table}

\par}

\section{Related Work}
\label{sec:background}
%  An AISQL query can filter reviews by product ID and use a natural-language
% condition to select those that report a defect

{\color{black}
\noindent\textbf{AISQL Systems.}
AISQL systems expose model inference through semantic operators such as \texttt{AI\_FILTER}~\cite{blendsql,dorbani2025beyond,cortexaisql,qi2026sema,glenn2026large}.
In addition to SQL interfaces, DataFrame and pipeline APIs let users apply semantic
operators to collections of records~\cite{lotus,palimpzest}. Users can also query an LLM as a data source~\cite{saeed2023querying}, or ask a multimodal agent a question
that requires both a database query and image analysis~\cite{nooralahzadeh2024explainable}.
For document analytics, these operations often
extract structured attributes or locate passages relevant to a query~\cite{urban2024eleet,lin2024towards,shankar2024docetl,li2025docdb}.
Planning semantic and relational operators together lets an engine use the
query plan to determine which inputs need inference~\cite{park2022end,plop,nousdb}.
\swan{} integrates semantic operators directly into DuckDB and uses existing
relational optimizations such as filter pushdown, while revisit other optimizations such as CTE materilziation.}

% Because LLM inference is the new bottlneck in semantic query, we revisit relational optimizations. For example, materializing a CTE
% that contains semantic operators may trigger model calls for rows that every
% reference to the CTE later discards. \textcolor{black}{Inlining the CTE lets each reference apply its own filters before inference.

\noindent\textbf{Reducing and representing join candidates.}
Semijoin reductions remove tuples that cannot contribute to the output~\cite{yannakakis1981algorithms,bernstein1981power}. On relational
workloads, the extra scans and hash probes can cost more. Predicate transfer~\cite{predicate_transfer} uses compact Bloom filters
to pass join-key restrictions between tables. Yannakakis+~\cite{wang2025yannakakis+}
\textcolor{black}{can move joins and aggregations} ahead of semijoins to reduce the data
those semijoins must process. The trade-off changes when LLM inference dominates
query latency. \swan{} applies exact semijoins before semantic evaluation
(Section~\ref{sec:opt-semijoin}). Removing the last occurrence of a distinct,
uncached input then saves an entire model call, which can outweigh the cost
of the extra scan.
When many matches remain, factorized representations store the
parts they share once~\cite{factorized,olteanu2012factorised}.
FFX~\cite{yasser2026factorized} uses Cascade Update to propagate the effects
of relational filters and joins through a factorized intermediate. Its semantic
operator, \texttt{llm\_map}, sends a compact representation to the model and
requests one prediction per logical tuple.
\textcolor{black}{Cortex AISQL~\cite{cortexaisql} can rewrite a pairwise semantic join as multi-label
classification, using values from one input as labels for rows in the other.
Both iPDB~\cite{kumarasinghe2026ipdb} and Featurized-Decomposition Join
(FDJ)~\cite{zeighami2025featurized} compare features extracted from the two inputs.
Rewriting the join or comparing extracted features can reduce latency by evaluating fewer
pairs with the LLM, sometimes at the cost of join accuracy. On supported joins, \swan{} uses answers to the original
predicates to prune candidates directly. When a predicate rejects a row or pair, the factor
graph discards every candidate that depends on it before enumerating joined tuples.}

\noindent\textbf{Trade-offs of Inference cost and answer quality.}
The cost of a semantic query also depends on which model answers each request.
Palimpzest with
Abacus~\cite{palimpzest,abacus} can select operator implementations under cost,
latency, and quality objectives. A common strategy is to let a cheaper model
handle confident predictions~\cite{kang2020approximate,lotus}. ScaleDoc~\cite{zhang2026scaledoc}
trains a proxy for each document predicate, and Chung et al.~\cite{googleproxy}
use lightweight proxies for semantic filtering and ranking in BigQuery. Streaming cascades can update
their routing thresholds as the more expensive model returns answers~\cite{liskowski2026streaming}.
ThalamusDB~\cite{thalamusdb} instead bounds uncertainty in a query result as it
evaluates more inputs. For AI Rank~\cite{zhao2025access,shin2026listk}, prior work selects sorting algorithms under inference budgets or combines listwise rankings for low-latency top-\(k\) retrieval.
In \swan{}, the user chooses the model and prompt. We assume that identical
requests receive the same response within a query, as query-level caching
reuses the first response. Under this assumption, \swan{} optimizes query
cost and latency while preserving answer accuracy.

\noindent\textbf{Semantic predicate placement and evaluation order.}
Predicate migration uses cost and selectivity to decide whether to evaluate
an expensive predicate before or after a join~\cite{hellerstein1993predicate}.
For semantic predicates, PLOP~\cite{plop} weighs the model calls saved by
filtering after a join against the cost of carrying more rows through the join.
\textcolor{black}{Cortex AISQL~\cite{cortexaisql} uses join cardinality estimates to place
\texttt{AI\_FILTER} before or after a join, aiming to minimize inference calls.
iPDB~\cite{kumarasinghe2026ipdb} uses key relationships to decide whether to apply a
semantic filter before a join to reduce the join input or after the join to avoid LLM
calls on unmatched rows.}
\textcolor{black}{\swan{} always pulls each semantic filter above the highest row-reducing relational operator it can safely cross.} On supported joins, a
factor graph keeps intermediate results compact and propagates rejections so
that the engine enumerates only the surviving joined tuples.
When several predicates apply to the same row, their order determines which
model calls a rejection can save. Adaptive query processing uses runtime
observations to reorder relational operators~\cite{avnur2000eddies,babu2004adaptive}
and ML predicates~\cite{kakkar2025aero}. Sema~\cite{qi2026sema} compares execution
paths on a sample, while Larch-Sel~\cite{larch} predicts which predicates are
likely to pass for each input. \textcolor{black}{Pull-up brings semantic predicates from different join inputs together.
\swan{} extends Larch-Sel's per-row ordering with multiplicity-aware costs and cold-start
calibration. It adjusts the cost of a model call for the number of rows that can share its
answer and uses early answers from the current query to refine each predicate's predicted
pass rate.}

\noindent\textbf{Sharing inference across requests.}
When the same instruction applies to several documents, prompt
batching includes the instruction once and sends the inputs together.
Batching methods choose how many inputs to group and to present~\cite{qi2026sema,nousdb,ji2025optimized},
Liu et al.~\cite{liu2024cliqueparcel} find that batching can change the answer
to an individual question and sometimes reduce accuracy. Prefix caching offers
another way to share work by letting the model server reuse computation for the common
prefix while processing each request separately. Liu et al.~\cite{liu2025optimizing}
reorder rows and fields to expose common prefixes, and Kalypso~\cite{son2026kalypso}
schedules successive operators to reuse cached state before eviction.
\swan{} keeps each prompt intact and uses query execution state to estimate
how many later requests will share its prefix. It pays for a provider cache
write when the expected savings on those reads exceed the write premium~\cite{openai_prompt_caching}.

\section{Conclusion}
\label{sec:conclusion}

We designed \swan{} to reduce the cost and latency of AISQL queries while
preserving answer quality. The engine keeps the user's model configuration
and prompt templates fixed. At planning time, the engine combines relational
filter pushdown and semijoin reduction with semantic filter pull-up and limit
pushdown to narrow the set of inputs that require inference. At runtime, we
extend Larch's learned ordering of semantic predicates by taking
into account how many rows can reuse each answer. When semantic filters are
pulled above a supported join, the engine stores shared inputs once in a
factor graph and propagates rejections through the graph so that it enumerates
only the surviving joined tuples. To lower the inference cost of the remaining requests,
the engine caches a shared prompt prefix when the expected savings on reads
exceed the premium for writing it.
These execution techniques are orthogonal to methods that trade answer quality
for lower inference cost. For example, \swan{} could prune and deduplicate inputs
before passing the remaining requests to a model cascade.
In the future, we plan to extend \swan{} to self-hosted,
open-weight models and study how the query engine can coordinate with serving
systems such as SGLang~\cite{zheng2024sglang} and vLLM~\cite{kwon2023efficient}.
We believe semantic query plans can guide KV prefix caching and continuous
batching at the model server to further reduce query latency.

% \begin{acks}
% \todo{Acknowledgements (PLOP authors for the hybrid queries and recorded runs).}
% \end{acks}

\bibliographystyle{ACM-Reference-Format}
\bibliography{paper}

\end{document}